\documentclass[letterpaper,10pt,conference]{ieeeconf}

\usepackage[T1]{fontenc}

\IEEEoverridecommandlockouts

\usepackage{float}

\usepackage{graphicx}%
\usepackage{multirow}%

\usepackage{amsmath,amssymb,amsfonts}%
\usepackage{amsxtra}
\usepackage{mathrsfs}%
\usepackage[title]{appendix}%
\usepackage{color,xcolor}
\usepackage{textcomp}%
\usepackage{manyfoot}%
\usepackage{booktabs}%
\usepackage{algorithm}%
\usepackage{algorithmicx}%
\usepackage{listings}%
\usepackage{orcidlink}
\usepackage{version}
\usepackage{enumerate}
\usepackage{subcaption}
\usepackage{mathtools}
\usepackage{nomencl}
\makenomenclature

\newtheorem{Proposition}{Proposition}
\newtheorem{Remark}{Remark}

\newtheorem{proof}{Proof}
\newtheorem{Theorem}{Theorem}

\newcommand{\sgn}{\mathrm{sgn}}

\begin{document}

\title{A Blended Approach to Observer Discretization}

\author{
Loïc Michel$^{1}$$^{\orcidlink{0000-0003-2630-7003}}$,
Malek Ghanes$^{1}$$^{\orcidlink{0000-0002-8940-1294}}$,
Franck Plestan$^{1}$$^{\orcidlink{0000-0001-8971-5106}}$,
Yannick Aoustin$^{1}$$^{\orcidlink{0000-0002-3484-117X}}$,
Jean-Pierre Barbot$^{1,2}$$^{\orcidlink{0000-0002-7723-2534}}$
\thanks{$^{1}$ Nantes Université, École Centrale Nantes, CNRS, LS2N, UMR 6004, F-44000, Nantes, France.  
Emails: \{loic.michel, malek.ghanes, franck.plestan\}@ec-nantes.fr, yannick.aoustin@univ-nantes.fr}
\thanks{$^{2}$ QUARTZ EA 7393, ENSEA, Cergy-Pontoise, France.  
Email: barbot@ensea.fr}
}

\maketitle

\begin{abstract} 

This article proposes a novel blended discretization framework for continuous-time nonlinear observers formulated under input–output injection form. The proposed framework combines a conventional discretization of the observer dynamics including an output-space averaging of the nonlinear injection based on an approximated integral mean-value formula. The averaged correction relies on a prior prediction of the measured output, yielding a more representative approximation of the nonlinear injection over each sampling interval. The resulting framework is applicable to any continuous-time observer written in the input-output injection form and can be naturally combined with homogeneous observation error correction terms, even when the input-output injection terms are not homogeneous. The effectiveness of the proposed framework is illustrated through the discretization of both a Luenberger observer and a homogeneous observer applied to a nonlinear controlled oscillator. In both cases, the simulation results demonstrate that the proposed blended discretization provides more accurate state estimation than conventional Euler-based discretization methods while preserving the convergence properties of the underlying continuous-time observers.

\end{abstract}
%\begin{IEEEkeywords}{\bf Keywords:} Discretization, Observer, implicit Euler method, homogeneous observer. 
%\end{IEEEkeywords}
\section{Introduction}

Within the field of digital control system theory \cite{Ogatal95}, this paper proposes the discretization of  observers for systems whose generic nonlinear model is under input-output injection form \cite{Glumineau} \cite{Krener_Respondek} \cite{Krener_Isidori}, which ensures state observability.
 A variety of continuous-time state estimation techniques reconstruct the system states from available input and output measurements. Without claiming to be exhaustive, we can mention: observers estimate the states using output error correction for linear systems \cite{luenberger1966}, nonlinear observer designs have been proposed for nonlinear systems \cite{isidori1995},
high-gain nonlinear observers \cite{ghauthier1991},
robust observer using sliding-mode theory \cite{utkin1992} and
nonlinear observers based on homogeneity, providing finite-time convergence of the estimation error \cite{levant1998} as well as finite-time and fixed-time convergence \cite{Polyakov2020}.
\\
   Often, it is preferable to use an observer rather than a differentiator when the model is reliable and provides additional information. Moreover, a differentiator is not convenient for non smooth systems. The discretization of state observers introduces additional challenges, particularly related to the choice of the sampling period, which significantly impacts stability, convergence rate, and robustness to noise.

In recent years, several rigorous discretization frameworks have been proposed for homogeneous and finite/fixed-time stable systems, with the objective of preserving structural properties such as homogeneity, finite-time convergence, or fixed-time convergence under explicit, implicit, or state-dependent discretizations \cite{Polyakov2019Consistent,Efimov2019Discretization,Polyakov2025Discretization,miranda2025finite}. \\
In contrast, the present work focuses on the discretization of nonlinear observers written under the observability output injection form, where the nonlinear terms depend only on the measured output and the input.
We propose a {\it blended discretization} combining a conventional time integration with an output-space averaging of the nonlinear injection. More specifically, a first explicit Euler prediction provides an estimate of the output at the next sampling instant. This prediction is then used to construct an averaged correction of the nonlinear term based on the integral mean-value formula.
Subsequently, the discretization of the homogeneous observer is revisited through the semi-implicit formulation inspired by the nonsmooth dynamical systems framework proposed originally by Acary $\&$ Brogliato \cite{Acary:2010}, exploiting their finite-time convergence and intrinsic robustness properties \cite{Rasool2}. It is  well established that such an implicit Euler discretization can circumvent the problem of chattering \cite{Acary_TAC}. To illustrate the proposed method, a nonlinear oscillator system has been considered. 

The rest of the paper is organized as follows. Errors arising from the discretization of a continuous system are first discussed in Sec.~\ref{sec:disc}.  A novel  discretization approach  is  proposed in Sec.~\ref{sec:Propodisc}.  Section~\ref{Homegeneous_Observer_Approach} presents a new observer discretization scheme. Section \ref{Conclusion} offers our conclusions and perspective\footnote{Simulation code can be found in the repository:
\\
$<$\scriptsize{\texttt{https://github.com/LoicMichelControl/IntegralDiscreteObservers}$>$}.}.

\section{Preliminary discussion about discretization}\label{sec:disc}
%
%\LM{
%\textbf{Control case:} Roughly speaking, when using Euler discretization of a continuous control scheme, the sampling period must be sufficiently small with respect to both open-loop and closed-loop dynamics.
%
%For example, consider the following one-dimensional system:
%\begin{eqnarray}
%\dot{x}(t)=a x(t) + u(t) \label{ex_lin_com}
%\end{eqnarray}
%
% slightly abusing notation, the exact discretization of \eqref{ex_lin_com} for $a\neq0$ is:
%\begin{eqnarray}
%x^+= \text{e}^{a\delta} x + \dfrac{\text{e}^{a\delta}-1}{a} u %\label{exact_disc_lin_com}
%\end{eqnarray}
%
%where $x^+=x((k+1)\delta)$, $x=x(k\delta)$, $u=u(k)$ and $\text{e}^{a\delta}=\sum_{i=0}^\infty \frac{(a\delta)^i}{i!}$.
%
%Now, consider designing a continuous control law $u=-ax+b x$ so that the continuous closed-loop dynamics become $\dot{x}=b x$. Developing $\text{e}^{a\delta}$ up to order $\delta^2$ in \eqref{exact_disc_lin_com} yields:
%
%\begin{align*}
%x^+ &= \left(1 + a \delta + \frac{a^2 \delta^2}{2}\right) x + \left(\delta + \frac{a \delta^2}{2}\right) b u + O(\delta^3)
%\end{align*}
%\begin{align}
%x^+= x + a \delta x + \frac{a^2 \delta^2}{2} x + b \delta u + \frac{a b \delta^2}{2} u + O(\delta^3).\label{ordre_2_lin_com}
%\end{align}
%
%Consequently, the second-order term in $\delta^2$ depends on both $a$ and $b$. Thus, in the case of a discretized control system, the approximation in $\delta^2$ depends on the open-loop and closed-loop dynamics\\
%}
%

%\LM{Throughout the paper, a zero-order hold with sampling time $\delta$, is used for the control.}

%\noindent %\textbf{Observer case:}
With respect to observer synthesis based on Euler discretization, the sampling period $\delta$ must be chosen sufficiently small with regard to the dynamics of the system to be observed.
Consider the following linear system:
\begin{equation}
\dot{x}(t)=A x(t) \quad \text{and} \quad y(t)=C x(t) \label{Ex_Lin_Auto}
\end{equation}
where $x\in \mathbb{R}^n$, $y \in \mathbb{R}^p$, and the system \eqref{Ex_Lin_Auto} is assumed to be observable.
\noindent
The corresponding exact discrete version of \eqref{Ex_Lin_Auto} reads:
\begin{eqnarray}
x^+= x + \delta A x + \sum_{i=2}^\infty \frac{(A\delta)^i}{i!} x.
\end{eqnarray}
A Luenberger-type observer \cite{luenberger1966} for system \eqref{Ex_Lin_Auto} is given by:
\begin{equation}
\dot{z}(t)=A z(t)  + K (y(t)-Cz(t)). \label{Luenberger}
\end{equation}
Applying a first-order Euler discretization with sampling period $\delta$ leads to:
\begin{equation}
z^+=z+ \delta( A z + K (y(t)-Cz(t))). \label{Euler_Luenberger}
\end{equation}
Let $e=x-z$ denote the observation error in the interval $[k \delta, (k+1) \delta)$. The corresponding discrete-time error dynamics associated to the observer \eqref{Euler_Luenberger} can be written as:
\begin{equation}
e^+=e+ \delta( A - KC) e + \sum_{i=2}^\infty \frac{(A\delta)^i}{i!} x,\label{Error_Euler_Luenberger}
\end{equation}
where the summation term gathers the higher-order terms of the Taylor expansion of the exponential matrix.
Hence, the sampling period $\delta$ must be selected small enough with respect to the intrinsic dynamics of the original system \eqref{Ex_Lin_Auto} and not with respect to the observer dynamics \eqref{Luenberger}.
\begin{Remark}
The previous comments about the sufficiently small value of $\delta$ for control and observation have nothing to do with the conditions for loss of observability and controllability for that point; see, for example, Hautus' theorem for linear systems \cite{Hautus72} and \cite{Sontag86} for bilinear systems. The criteria for loss of observability or controllability are less restrictive and are all indirectly related to the Whittaker–Nyquist–Shannon theorem \cite{Shannon49}. Given that $\delta$ is sufficiently small, the properties of controllability and observability are generically preserved.       
\end{Remark}

\subsection{Discussion on approximated discretization}
{Let us consider} the following mono-dimensional system, not necessarily smooth, but without chattering or other Zeno phenomena:
\begin{equation}
    \dot{x}(t)=f(x(t)). \label{One_dim_non_smooth}
\end{equation}
Consider the integral of \eqref{One_dim_non_smooth} over $[k \delta, (k + 1)\delta)$:
\begin{equation}\label{int_original}
x^+-x= \displaystyle \int_{k \delta}^{(k + 1)\delta} \dot{x}(\tau)\text{d}\tau=\displaystyle \int_{k \delta}^{(k + 1)\delta} f(x(\tau))\text{d}\tau,
\end{equation}
which gives the Riemann integral approximation with a step of $\delta / n$:
\begin{equation}
    x^+-x=\sum_{i=1}^n f\left(x\left(\frac{(i-1)\delta}{n}+ k \delta \right)  \right) \frac{\delta}{n}. \label{Riemann}
 \end{equation}  
 % MG: par rapport à la remarque de la formule en quadrature
% \MG{This approximation should rather be interpreted as an output-space averaging operator than as a standard quadrature rule.} \JP{Pourquoi cette phrase ?}
%\MG{OK Jean-Pierre pour supprimer cette phrase avec la proposition que tu as rajouté}
By displaying the term $x^+-x$ in the right hand side of \eqref{Riemann}, one obtains:
\begin{equation}
    x^+=x + \frac{\delta}{x^+-x}  \sum_{i=1}^n f \left(x \left(\frac{(i-1)\delta }{n}+ k \delta \right) \right) \frac{x^+-x}{n}.
    \label{Riemann_Modi}
 \end{equation}  
From \eqref{Riemann_Modi}, it is possible to use, under some condition, an integral in space instead of the integral in time, which gives:
 \begin{equation}
    x^+-x= \frac{\delta}{x^+-x} \displaystyle \int_{x}^{x^+} f(\xi) \text{d} \xi. \label{Average_Formula}
 \end{equation} 
This equation can be approximated by the following Riemann sum:
\begin{equation}
    x^+=x + \frac{\delta}{x^+-x}  \sum_{i=1}^n f \left( \left(\frac{(i-1)(x^+-x) }{n}+ x \right) \right) \frac{x^+-x}{n}. \label{Riemann_space}
 \end{equation} 
\begin{Proposition}
The integral in time \eqref{int_original} is equivalent to the 
spatial integral \eqref{Average_Formula}, if the following equality holds:
\begin{equation}
x(\frac{(i-1)\delta}{n}+k\delta)=\frac{(i-1)}{n}(x^+-x)+x. \label{eq:equitimespace}   
\end{equation}
\label{Prop1}
\end{Proposition}
The proof follows directly from the comparison of \eqref{Riemann_Modi} and \eqref{Riemann_space}.\\
The proposed output-space averaging complements conventional time integration schemes by exploiting the structure of the observability output injection, where the nonlinear term depends exclusively on the measured output and input. This naturally leads to the proposed blended discretization, combining time integration of the observer dynamics with output-space averaging of the nonlinear injection.\\
The gauge (i.e. the infinitesimal distance at each step) should be variable, as in Kurzweil–Henstock integrals to link the time variable in function $f$ and the integration step in function of $x$. %Nevertheless, we establish its usefulness in the proposed method in the next sections.\\
%The Kurzweil–Henstock integrals is useful in the context of Zeno phenomena; see for example, \cite{YBBD11}. 
Nevertheless, if a Filippov solution \cite{Filippov} exists, a simpler and more accurate discretization scheme is proposed in \cite{Acary:2010} as an implicit discretization. This discretization method will be used to discretize the homogeneous terms of the observation error corrector.
%Let us consider nonlinear systems that are not smooth and with jump and chattering. Then, excluding the Kurzweil-Henstock method, only Euler-type discretization is possible, but which one?\\

\subsection{Recall on implicit discretization}
We recall the implicit Euler discretization approach that will be used regarding the discretization of the homogeneous observers. 
Consider the following simple system:
\begin{equation}
    \dot{x}(t)=-\sgn(x(t)). \label{Eq:sign}
\end{equation}
An explicit Euler discretization generates chattering of amplitude $2 \delta$ around the origin. However, an implicit Euler discretization \cite{Acary:2010} does not generate chattering. The discretization of \eqref{Eq:sign} reads:
\begin{equation}
    %x^+=x - \sgn(x^+), \label{Euler_imp_sur_sign}
    x^+=x - \delta \sgn(x^+) + O(\delta^2), \label{Euler_imp_sur_sign}
\end{equation}
with  $\sgn(x^+)=\sgn(x)$  if $|x| > \delta$ and $\sgn(x^+)=\frac{x}{\delta}$ when $|x| \leq \delta$. The term $O(\delta^2)$ refers to discretization errors. 

\section{Proposed discretization approach}\label{sec:Propodisc}
\paragraph{Context $\&$ Motivation}
From a discretization point of view, in order to highlight the difference between a differentiator and an observer,  let us consider the observability output injection form\footnote{Functions $f_1,\cdots,f_n$ are called ''Input-Output injections'' terms.} \cite{Krener1983LinearizationBO}:
% --------------------- Eq. (4)
\begin{equation}
\begin{aligned}
\dot{x}_1(t)&= x_2(t)+f_1(x_1(t),u(t))  \\
\dot{x}_2(t)&= x_3(t)+f_2(x_1(t),u(t))  \\
 \vdots &=  \vdots  \\
\dot{x}_n(t)&=  {\sum_{i=2}^n a_i x_i(t)}+f_n(x_1(t),u(t)) + d(t), 
\end{aligned}
\label{Observability_output_injection_form}
\end{equation}
 where the measured output is $x_1$ and the disturbance $d$ is bounded.  The expression \eqref{Observability_output_injection_form} includes a perturbation, which matches with respect to the observability property, i.e., the relative degree  \cite{isidori1985nonlinear} with respect to perturbation $d$ is maximal (see also Drazemovic for a definition of matching condition in control frame \cite{DRAZENOVIC1969}). \\
 If the condition $\forall i \in [1,\, n-1], f_i=0$ is satisfied, then a wide range of differentiators can be considered, assuming that the highest-order derivative $\dot{x}_n$ satisfies appropriate regularity conditions (e.g., boundedness or Lipschitz continuity), and the first-order discretization in the sampling period $\delta$ of these differentiators is then well known, see \cite{ floquet2007super}, \cite{entrelacement}, \cite{HNTF99}, \cite{Besancon07}, \cite{GZDB2021}, \cite{Bernard19}, etc. 
Unlike existing discretization frameworks (e.g. \cite{Polyakov2019Consistent,Efimov2019Discretization,Polyakov2025Discretization,miranda2025finite}), which aim at preserving structural properties of the complete dynamical system, the proposed approach focuses on the approximation of the nonlinear output injection appearing in the observability output injection form \eqref{Observability_output_injection_form}. Since the nonlinear term depends exclusively on the measured output and the input, an averaged approximation based on the integral mean-value formula can be constructed. This naturally leads to a blended discretization combining a conventional time integration with an output-space averaging of the nonlinear injection.\\
Let us rewrite \eqref{Observability_output_injection_form} in compact form:
 \begin{equation}
     \dot{x}(t)=A x(t) + F(x_1(t),u(t))+ D d'(t) \label{compact_injection_form},
 \end{equation}
 with $D^{\top}=(0,...,0,1)$, $d'(t)=\sum_{i=2}^n a_i x_i(t)+ d(t)$ and $F(x_1(t),u(t))^{\top}=(f_1(x_1(t),u(t)),...,f_n(x_1(t),u(t)))$. 
 
 \noindent
 Based on this representation, a differentiator associated with  \eqref{compact_injection_form} can be written in the compact form  $\dot{z}(t)=G(z(t),x_1(t)-z_1(t))$  if $F(x_1(t),u(t)) = 0$. In the more general case, assuming that $F(x_1(t),u(t)) \neq 0$, a general observer form can be expressed as:
\begin{equation}
    \dot{z}(t)=G(z(t),x_1(t)-z_1(t))+F(x_1(t),u(t)). \label{General_observer_form}
\end{equation}
where $F$ contains only the known terms $x_1$ and $u$, and $G$ contains the corrective terms. By defining the observation error $e(t)=x(t)-z(t)$, we obtain the following %error 
dynamics:
\begin{equation}
    \dot{e}(t)=A x(t)-G(z(t),x_1(t)-z_1(t))+D d'(t), \label{General__error_observer_form}
\end{equation}
which is the same error dynamics
%same dynamic 
as for the differentiator, i.e., considering $F(x_1,u)=0$. \\
But what happens to an observer when it is discretized?\\
Under the control law $u(t)=u$, $\forall t \in [k\delta, (k+1 )\delta)$, the explicit Euler discretization of \eqref{compact_injection_form} gives:
 \begin{equation}
     x^+=x+\delta (A x + F(x_1,u)+ D d')+\text{O}_{exp}(\delta^2) \label{Euler_exp_compact_injection_form}
 \end{equation}
and the implicit Euler discretization of \eqref{compact_injection_form} is:
 \begin{equation}
     x^+=x+\delta (A x^+ + F(x_1^+,u)+ D d'^+)+\text{O}_{imp}(\delta^2), \label{Euler_imp_compact_injection_form}
 \end{equation}
 where $\text{O}_{exp}(\delta^2)$ and $\text{O}_{imp}(\delta^2)$ are, respectively, the discretization errors of the explicit and implicit Euler schemes. Notice that in \eqref{Euler_imp_compact_injection_form} the term $F(x_1^+,u)$ is function of $u$ and not $u^+$ because $u(t)=u$ during all the sampling period.\\
 Comparing \eqref{Euler_exp_compact_injection_form} and \eqref{Euler_imp_compact_injection_form}, excluding chattering phenomena, there is no reason for $\text{O}_{exp}(\delta^2)$ to be smaller or greater than  $\text{O}_{imp}(\delta^2)$. However, based on the proposition \ref{Prop1}, it is possible to use \eqref{Average_Formula}, if the condition \eqref{eq:equitimespace} is verified, which is approximately the case for $\delta$ sufficiently small in order to neglect all terms\footnote{$\exists~ \text{a constant}~C: \text{O}(\delta^2)\leq C(\delta^2)$} in $\text{O}(\delta^2)$.
 \paragraph{Towards blended discretization}
 Based on Proposition~\ref{Prop1}, the nonlinear output injection appearing in the explicit and implicit Euler discretizations \eqref{Euler_exp_compact_injection_form} and \eqref{Euler_imp_compact_injection_form} can be approximated by its average value over the measured output variation. This leads to the following blended discretization:

 \begin{equation}
\scalebox{0.9}{
$
     x^+=x+\delta \left(A x^+ +\frac{1}{x_1^+-x_1}\displaystyle\int_{x_1}^{x_1^+} F(\xi,u) \text{d} \xi + D d'^+ \right)+\text{O}_{ave}(\delta^2).$
}
\label{Euler_ave_compact_injection_form}
\end{equation}
The averaging is performed only with respect to $x_1$ since, by construction of the observability output injection form \eqref{compact_injection_form}, every nonlinear term depends exclusively on the measured output. Hence, the proposed correction approximates only the nonlinear output injection.
%\cancel{ while leaving the linear dynamics unchanged}\JP{Il y a des termes lineaires en $x_1$ dans l'injection}.
\begin{Remark}
If \eqref{eq:equitimespace} of proposition \ref{Prop1} is verified and the system is $\dot{x}=F(x_1,u)$, then $O_{ave}(\delta^2)=0$.
\end{Remark}
 But, how to design an observer for \eqref{Euler_ave_compact_injection_form}? Obviously,  $d'$ is unknown and cannot be considered in the observer dynamic. Furthermore, $x_1^+$ is also unknown, so, on the basis of the explicit Euler discretization, we propose firstly to design a generic framework for observer in continuous time, considering a general form of continuous time observer.
 
 \noindent
 We have: $$\dot{\hat{x}}(t)=G(\hat{x}(t),x_1(t)-\hat{x}_1(t))+F(x_1(t),u(t))$$ that gives for an explicit Euler discretization:\\
  \begin{equation}
     \hat{x}^+=\hat{x}+\delta (G(\hat{x},x_1-\hat{x}_1)+F(x_1,u) ),\label{Euler_exp_compact_observer}
 \end{equation}
 and the observation error is:
   \begin{equation}
     {e}^+=e+\delta (Ax+Dd'-G(\hat{x},x_1-\hat{x}_1))+\text{O}_{exp}(\delta^2). \label{Euler_exp_compact_error_observer}
 \end{equation}
 From this first state estimation of $x^+$, it is possible to use the estimation $\hat{x}_1$ from  \eqref{Euler_exp_compact_observer} to design a second and refined observer:
  \begin{equation}
     z^+=z+\delta G(z,x_1-z_1)+\dfrac{\delta}{\hat{x}_1^+-x_1}\displaystyle\int_{x_1}^{\hat{x}_1^+}F(\xi,u) \text{d}\xi, \label{Euler_ave_compact_observer}
 \end{equation}
and the observation error $e=x-z$ between \eqref{Euler_ave_compact_injection_form} and \eqref{Euler_ave_compact_observer} reads as:
   \begin{equation}
   \begin{array}{lcl}
     e^+&=&e+\delta \left(A x^+ +\dfrac{1}{x_1^+-x_1}\displaystyle\int_{x_1}^{x_1^+} F(\xi,u) \text{d} \xi + D d'^+\right. \\
     &-&\left.G(z,e_1)-\dfrac{1}{\hat{x}_1^+-x_1}\displaystyle\int_{x_1}^{\hat{x}_1^+}F(\xi,u) \text{d}\xi\right)+\text{O}_{ave}(\delta^2).
     \label{Euler_ave_compact_observer_erreur}
     \end{array}
 \end{equation}
\begin{Theorem}
\label{th:average}
Assume that for any constant input $u$, $F(x_1,u)$ is continuously differentiable in $x_1$. If the prediction $\hat{x}_1^+$ generated by
\eqref{Euler_exp_compact_observer}
satisfies:
\[
\hat{x}_1^+\rightarrow x_1^+,
\]
then the refinement yields:
\[
\frac{1}{\hat{x}_1^+-x_1}
\int_{x_1}^{\hat{x}_1^+}F(\xi,u)\text{d}\xi
\rightarrow
\frac{1}{x_1^+-x_1}
\int_{x_1}^{x_1^+}F(\xi,u)\text{d}\xi.
\]
Consequently, the proposed observer
\eqref{Euler_ave_compact_observer}
is a consistent discretization of
\eqref{General_observer_form},
with local truncation error
$\mathrm{O}_{ave}(\delta^2)$.
\end{Theorem}
\begin{proof}
The mean-value theorem for integrals ensures that there exist
$\eta\in(x_1,x_1^+)$ and
$\hat\eta\in(x_1,\hat{x}_1^+)$ satisfying:
\[
\frac{1}{x_1^+-x_1}
\int_{x_1}^{x_1^+}F(\xi,u)\text{d}\xi
=
F(\eta,u),
\]
and
\[
\frac{1}{\hat{x}_1^+-x_1}
\int_{x_1}^{\hat{x}_1^+}F(\xi,u)\text{d}\xi
=
F(\hat\eta,u).
\]
Since $F$ is continuous and
$\hat{x}_1^+\rightarrow x_1^+$,
one obtains
$F(\hat\eta,u)\rightarrow F(\eta,u)$.
Substituting this result into
\eqref{Euler_ave_compact_observer_erreur}
proves that the proposed correction preserves the local truncation error
$\mathrm{O}_{ave}(\delta^2)$.\hfill  $\Box$
\end{proof}
According to Theorem~\ref{th:average}, the proposed correction is consistent with the averaged discretization of the nonlinear output injection. Moreover, when the prediction satisfies $\hat{x}_1^+\approx x_1^+$, the averaged nonlinear term used in \eqref{Euler_ave_compact_observer} converges towards the exact averaged term appearing in \eqref{Euler_ave_compact_injection_form}. Consequently, the second observer reduces the approximation error introduced by the nonlinear injection with respect to the first prediction step. This property will be illustrated in the next section for the homogeneous observer proposed in \cite{levant1998}.

% Cette phrase a été critiquée par le même reviewer:

%This two-step procedure using two observers seems to improve the accuracy of the state estimation when $\hat{x}_1^+\simeq x_1^+$ (i.e., a small $\delta$ or a good output prediction).  This will be particularly shown in the next section based on the discretization of homogeneous observer \cite{levant1998robust}.

\subsection*{Illustrative example}

To illustrate our proposed approach, consider the following state model of a nonlinear controlled oscillator: 
\begin{equation}
  \left(\begin{array}{c}\dot{x}_1(t) \\\dot{x}_2(t)\end{array}\right)=
-\left(\begin{array}{c}x_2(t) - x_1(t)(x_1(t)^2-1)u(t) \\-x_1(t) \end{array}\right)
\label{eq:statemodel}
\end{equation}
\noindent
where $x_1$ and $x_2$ are, respectively, position and speed, $u$ is the input of the system, and $x_1$ is the measured state.
The discretized model of \eqref{eq:statemodel} using the usual explicit Euler method reads as follows:  
\begin{equation}
\begin{array}{lcl}
  x_1^+& = &x_1+\delta (x_2+f_1(x_1,u))+\text{O}_{exp,1}(\delta^2) \\
  x_2^+& = & x_2+\delta f_2(x_1,u)+\text{O}_{exp,2}(\delta^2)
\end{array}\label{eq:discretequ}
\end{equation}
where the functions $f_1$ and $f_2$ are defined as:
 $f_1(x_1,u)=-x_1(x_1^2-1) u$ and $f_2(x_1,u)=-x_1$. %Applying the implicit Euler method to \eqref{eq:discretequ}, one gets:
 % Il faut applique l'implicite au système et à l'explcite discrétisé
 Starting from the same initial conditions for $x_1$, $x_2$, the dynamic behavior using the implicit scheme applied to \eqref{eq:statemodel} yields:
\begin{equation}
\begin{array}{lcl}
  x_1^+& = &x_1+\delta (x_2^++f_1(x_1^+,u))+\text{O}_{imp,1}(\delta^2) \\
  x_2^+& = & x_2+\delta f_2(x_1^+,u)+\text{O}_{imp,2}(\delta^2).
\end{array}\label{eq:discrete_imp}
\end{equation}
Let us define an  error signal as follows:
\begin{equation}
e_{1, x}=x_1-\hat{x}_1.
\end{equation}
A  simple explicit Euler discretized Luenberger observer is:
\begin{equation}
\begin{array}{lcl}
  \hat{x}_2^+& = &\hat{x}_2 +\delta(f_2(x_1,u)+k_2 e_{1, x} )
  \\
  \hat{x}_1^+& = &\hat{x}_1 +\delta (\hat{x}_2+f_1(x_1,u)+k_1 e_{1, x} ). 
\end{array} \label{Example_Expli_Luenberger}
\end{equation}
Now, to better approximate the continuous behavior of \eqref{eq:statemodel}, from \eqref{Example_Expli_Luenberger} and \eqref{Average_Formula}, a second
discrete time Luenberger observer can be written as follows:
\begin{equation}
\begin{array}{lcl} \label{Average_Discret_Luenberger}
  z_2^+& = &z_2 + \delta(k_2 e_{1, z} ) +\frac{\delta} {\mathcal{F}}\displaystyle \int_{x_{1}}^{\hat x_{1}^{+}} f_2(\xi) \, \text{d} \xi \\\\
  z_1^+& = &z_1 +\delta (z_2+k_1 e_{1, z} ) +\frac{\delta}{\mathcal{F}}\displaystyle \int_{x_1}^{\hat{x}_1^+} f_1(\xi) \, \text{d}\xi
\end{array}
\end{equation}
where
\begin{equation}
\mathcal{F} = \text{sgn}{(\hat{x}_1^+-x_1)}\text{max}(|\hat{x}_1^+- x_1|,\epsilon) 
\label{f_definition}
\end{equation}
with $\epsilon$ chosen to overcome numerical problems and $e_{1, z}=x_1-z_1$.
%with \begin{equation} \label{regularization}
%    \mathcal{F}=\dfrac{1}{\sgn(\hat{x}_1^+-x_1)\text{max}(|\hat{x}_1^+- x_1|,10^{-12})},\end{equation}
    %(which includes a maximum function to prevent from the division by zero), 
%    $\sgn{(0)} = 0.5$, and $e_{1, z} = x_{1}-\hat{z}_1$. 
    % Par rapport à la régularisation à 10^{-12})
%\MG{The regularization in \eqref{regularization} is introduced solely for numerical implementation purposes in order to prevent floating-point division by zero.}

\begin{figure}[htbp]
\begin{center}
\includegraphics[scale=0.11,trim =0 0 0 0,clip=true]{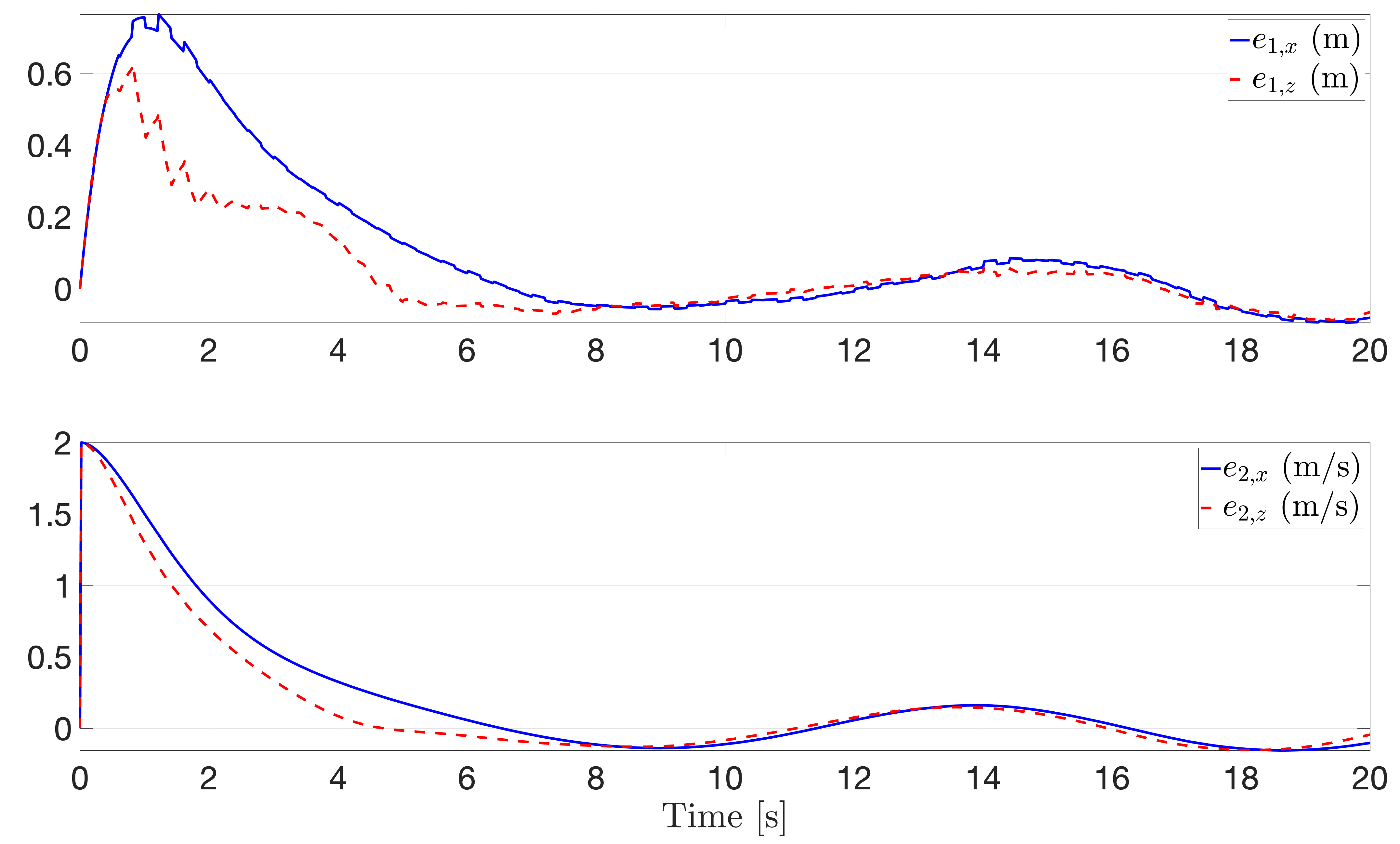}%
\end{center}
\caption{Luenberger estimation error: ${e}_{1,x}, {e}_{1,z}$ (top) and ${e}_{2,x}, {e}_{2,z}$ (bottom).}
\label{Lulu_error}
\end{figure}

The system is simulated over 20 seconds using a discrete time-step of $10^{-5}$s with the initial conditions $x_1(0) = 0.1$m, $x_2(0) = 2$m/s. The input $u$ is a $\{0,1\}$-square signal. The Luenberger observer is implemented with the time-step of $\delta=0.02$s. The parameters of the observer have been chosen to ensure a satisfactory convergence of the observation error with respect to 
the systems dynamics. They are set to {$K_1 = 2$, $K_2 = 1$}. The initial conditions of the observer states are $\hat{x}_1(0)=z_1(0) = 0.1$m and $\hat{x}_2(0)=z_2(0) = 0$m/s; a sine perturbation $0.1 \sin( 0.2 \pi  t)$ is also added to the system.
Figure \ref{Lulu_error} illustrates the estimation errors. 
%Better convergence properties 
Smaller estimation errors are observed for ${z}$ compared to $\hat{x}$. This accuracy improvement highlights the efficiency of the estimation refinement %thanks to the integral approximation of the time step 
% Ici l'intégrale n'approche pas le pas de temps.
thanks to the averaged approximation of the nonlinear output injection
(see. Eq.  \eqref{Average_Discret_Luenberger}), despite the rough tuning of the Luenberger parameters.
%\begin{figure}[htbp]
%\begin{center}
%\includegraphics[scale=0.11,trim =0 0 0 0,clip=true]{Figures_CDC/Lulu_state.png}%
%\end{center}
%\caption{Luenberger state estimation: $x_1, \hat{x}_1, \hat{z}_1$ (top) and $x_2, \hat{x}_2, \hat{z}_2$ (bottom).}
%\label{Lulu_state}
%\end{figure}

Table \eqref{SSE_hom_obs} illustrates the evaluation of the sum of square error (SSE) with respect to each error of the observer. The lower SSE values obtained with the refined observer $z$ indicate an improvement of the estimation accuracy compared with the prediction observer $\hat{x}$, illustrating the benefit of the proposed integral formulation. %\JP{Je propose, de renvoyer au tableau III.}

%\begin{table}[!h]
%\begin{center}
%\begin{tabular}{c|c}
%& SSE error \\
%\hline
%estimation error $\hat{x}_1$ & 0.003150  \\
%estimation error $\hat{x}_2$ & 0.012278  \\
%estimation error $\hat{z}_1$ & 0.002057  \\
%estimation error $\hat{z}_2$ & 0.010887  \\
%\end{tabular}
%\caption{SSE error for the Luenberger observer.}
%\label{SSE_lulu}
%\end{center}
%\end{table}
\section{The homogeneous Observer case}
\label{Homegeneous_Observer_Approach}
Based on the previous sections and the semi-implicit discretization of homogeneous differentiator proposed in \cite{michel_ifac}, it is possible to propose a new observation discretization scheme, which improves the accuracy of the observed state. Considering again the input output injection form \eqref{Observability_output_injection_form} a homogeneous observer can be written as follows:  
 % --------------------- Eq. (15)
  \begin{equation}
 \begin{aligned}
\dot{\hat{x}}_1(t)&=\hat{x}_2(t)+f_1(x_1(t),u(t))+\lambda_1 \lceil e_{1,x}(t) \rfloor^\alpha \\
\dot{\hat{x}}_2(t)&=\hat{x}_3(t)+f_2(x_1(t),u(t))+\lambda_2 \lceil e_{1,x}(t)\rfloor^{2\alpha-1} \\
  \vdots&= \vdots  \\
\dot{\hat{x}}_n(t)&= f_n(x_1(t),u(t))+\lambda_n \lceil e_{1,x}(t) \rfloor^{n\alpha-(n-1)}, 
 \end{aligned}
  \label{continuous_observer}
 \end{equation}
where $\lambda_i$, $i\in [1,\, n]$ are the observer gains,  $f_1, f_2,\hdots, f_n$ are the known functions appearing in \eqref{Observability_output_injection_form}, based on available information and $e_{1,x}(t)=x_1(t)-\hat{x}_1(t)$. These functions and the available information (see e.g. \cite{Glumineau}) are possibly discontinuous.
From \eqref{Observability_output_injection_form} and \eqref{continuous_observer}, the observation error dynamics is:
 % --------------------- Eq. (16)
  \begin{equation}
 \begin{aligned}
\dot{e}_{1,x}(t)&=e_2(t)-\lambda_1 \lceil e_{1,x}(t) \rfloor^\alpha  \\
\dot{e}_{2,x}(t)&=e_3(t)-\lambda_2 \lceil e_{1,x}(t) \rfloor^{2\alpha-1}\\
  \vdots &=  \vdots  \\
\dot{e}_{n,x}(t)&= d'-\lambda_n \lceil e_{1,x}(t) \rfloor^{n\alpha-(n-1)} ,
 \end{aligned}
\label{origina_error}
   \end{equation}
with $e_{i,x}(t)=x_i(t)-\hat{x}_i(t)$, $\alpha\in[\frac{n-1}{n}, 1]$ and $d'=d+\sum_{i=2}^n a_i x_i$. It implies that the original state must be bounded, which is usually the case for physical system (except for some cases such as the number of revolutions of an electric machine or other pathological cases). \\
Now, let us first {rewrite} the homogeneous semi-implicit discrete-time observer \cite{LoicVSS2022}:
\begin{equation} \label{General_Semi_Imp_Observor_Imp}
\begin{array}{lcl}
   \hat{x}_n^+& = & \hat{x}_n +\delta\left(f_n(x_1,u)+\lambda_n | e_{1, x} |^{n\alpha-(n-1)} \mathcal{N}_n(e_{1, x})\right) \\
   \vdots & & \vdots \\
  \hat{x}_2^+& = &\hat{x}_2 +\delta\left(\hat{x}_3^++f_2(x_1,u)+\lambda_{2} | e_{1, x} |^{2\alpha-1} \mathcal{N}_2(e_{1, x})\right)
  \\
  \hat{x}_1^+& = &\hat{x}_1 +\delta \left(\hat{x}_2^++f_1(x_1,u) +\lambda_1 | e_{1, x} |^{\alpha} \mathcal{N}_1(e_{1, x})\right). 
\end{array}
\end{equation} 
\noindent Remark that the implicit Euler discretization requires to compute $\hat{x}_n^+$ before $\hat{x}_{n-1}^+$ in order to update the corresponding terms in the decreasing order.
A generic writing of the associated projectors can be designed as $\mathcal{N}_{q}(e_{i,x})$: 
\begin{flalign}
\mathcal{N}_{q}(e_{1,x}):= 
\left\{\begin{array}{l}
{\dfrac{\lceil e_{1,x}\rfloor^{q(1-\alpha)}}{ \lambda_{q} \delta^q} } \, \mathrm{if} \, e_{1,x} \in SD_q(e_{1,x}) \hspace{2mm} \\ 
\sgn(e_{1,x}) \, \mathrm{if} \, e_{1,x} \not\in SD_q(e_{1,x})  \hspace{2mm}  \\ 
\end{array} \right., \label{projectorNi}
\end{flalign}
with $q\in \{1,\,2,\cdots\,n\}$ the row of the layer, $i$ the considered layer and  $SD_q(e_{1,x})$ is defined as follows $SD_q(e_{1,x})=\{e_{1,x}/ |e_{1,x}|^{q(1-{\alpha})}  <  \lambda_{q} h^q \}$.
% \alpha au lieu de \alpha_i
The error signal of the second observer is $e_{1, z} = x_{1}-{z}_1$, and  the second observer is: 
{\footnotesize
\begin{equation} \label{General_Semi_Imp_Observor_ave}
\begin{array}{lcl}
   z_n^+& = & {z}_n \\
   &+&\delta \left(\frac{1}{\mathcal{F}}\displaystyle \int_{x_1}^{\hat{x}_1^+} f_n(\xi,u) \, \text{d}\xi+\lambda_n | e_{1, z} |^{n\alpha-(n-1)} \mathcal{N}_n(e_{1, z})\right) \\
   \vdots & & \vdots \\
  z_2^+& = &z_2 \\
  &+&\delta \left(z_3^++\frac{1}{\mathcal{F}}\displaystyle \int_{x_1}^{\hat{x}_1^+} f_2(\xi,u) \, \text{d}\xi+\lambda_{2} | e_{1, z} |^{2\alpha-1} \mathcal{N}_2(e_{1, z}) \right)
  \\
  z_1^+& = &z_1 \\
  &+&\delta \left(z_2^++\frac{1}{\mathcal{F}}\displaystyle \int_{x_1}^{\hat{x}_1^+} f_1(\xi,u) \, \text{d}\xi +\lambda_1 | e_{1, z} |^{\alpha} \mathcal{N}_1(e_{1, z})\right), 
\end{array} 
\end{equation} }
with $e_{i, z}=x_i-z_i$ for $i\in \{1,2,...,n\}$. 
\subsection*{Continuation of the illustrative example} 
Consider again the system \eqref{eq:statemodel}. From \eqref{continuous_observer}, the following continuous time homogeneous observer can be designed:
\begin{eqnarray}
\dot{\hat{x}}_1(t)&=& \hat{x}_2(t)+f_1(x_1(t),u(t)) +\lambda_1 \lceil e_{1, x}(t) \rfloor^{\alpha_1} \nonumber \\
\dot{\hat{x}}_2(t)&=& f_2(x_1(t),u(t))+\lambda_2 \lceil e_{1, x}(t) \rfloor^{2\alpha_1-1} \label{observateur_hommogene_example}
\end{eqnarray}
with $e_{1, x}(t)=x_1(t)-\hat{x}_1(t)$. Then, a first homogeneous semi-implicit discrete-time observer is defined such as:
\begin{equation}
\begin{array}{lcl}
  \hat{x}_2^+& = &\hat{x}_2 +\delta(f_2(x_1,u)+\lambda_2 | e_{1, x} |^{2\alpha_1-1} \mathcal{N}_2(e_{1, x}))
  \\
  \hat{x}_1^+& = &\hat{x}_1 +\delta \left(\hat{x}_2^++f_1(x_1,u) +\lambda_1 | e_{1, x} |^{\alpha_1} \mathcal{N}_1(e_{1, x})\right). 
\end{array}
\end{equation}
Let us define the error signal as follows:
\begin{equation}
e_{1, z} = x_{1}-z_1.
\end{equation} 
Now, in order to better approximate the continuous behavior of \eqref{eq:statemodel}, a second homogeneous semi-implicit discrete-time observer is defined by using the integral formula to the functions $f_2$ and $f_1$. It yields:
\begin{equation}
\begin{array}{lcl}
  z_2^+ = z_2 +\delta(\lambda_2 | e_{1, z} |^{2\alpha_1-1} \mathcal{N}_2(e_{1, z})) + \frac{\delta}{\mathcal{F}}\displaystyle \int_{x_{1}}^{\hat x_{1}^{+}} f_2(\xi) \, \text{d} \xi \\\\
  z_1^+ =z_1 +\delta(z_2^++\lambda_1 | e_{1, z} |^{\alpha_1} \mathcal{N}_1(e_{1, z})) + \frac{\delta}{\mathcal{F}} \displaystyle \int_{x_1}^{\hat{x}_1^+} f_1(\xi) \, \text{d}\xi
\end{array}.
\end{equation}

%\begin{array}{lcl}
%  \hat{z}_2^+& = &\hat{z}_2 +\delta(\lambda_2 | e_{1, z} |^{2\alpha_1-1} \mathcal{N}_2(e_{1, z}))  \\
%  & & -\delta \mathcal{F}\displaystyle \int_{x_{1}}^{\hat x_{1}^{+}} f_2(\xi) \, \text{d} \xi \\\\
%  \hat{z}_1^+& = &\hat{z}_1 +\delta(\hat{z}_2^++\lambda_1 | e_{1, z} |^{\alpha_1} \mathcal{N}_1(e_{1, z}))\\
%  & &-\delta\mathcal{F}\displaystyle \int_{x_1}^{\hat{x}_1^+} f_1(\xi) \, \text{d}\xi
%\end{array}
%
% Par rapport à la régularisation (fait avant en (32))
%\MG{The regularization is introduced solely for numerical implementation purposes in order to prevent floating-point division by zero. This implementation detail is now clearly distinguished from the theoretical formulation.}
%
\noindent
where $\mathcal{F}$ is defined in \eqref{f_definition}.

\begin{figure}[htbp]
\begin{center}
\includegraphics[scale=0.11,trim =0 0 0 0,clip=true]{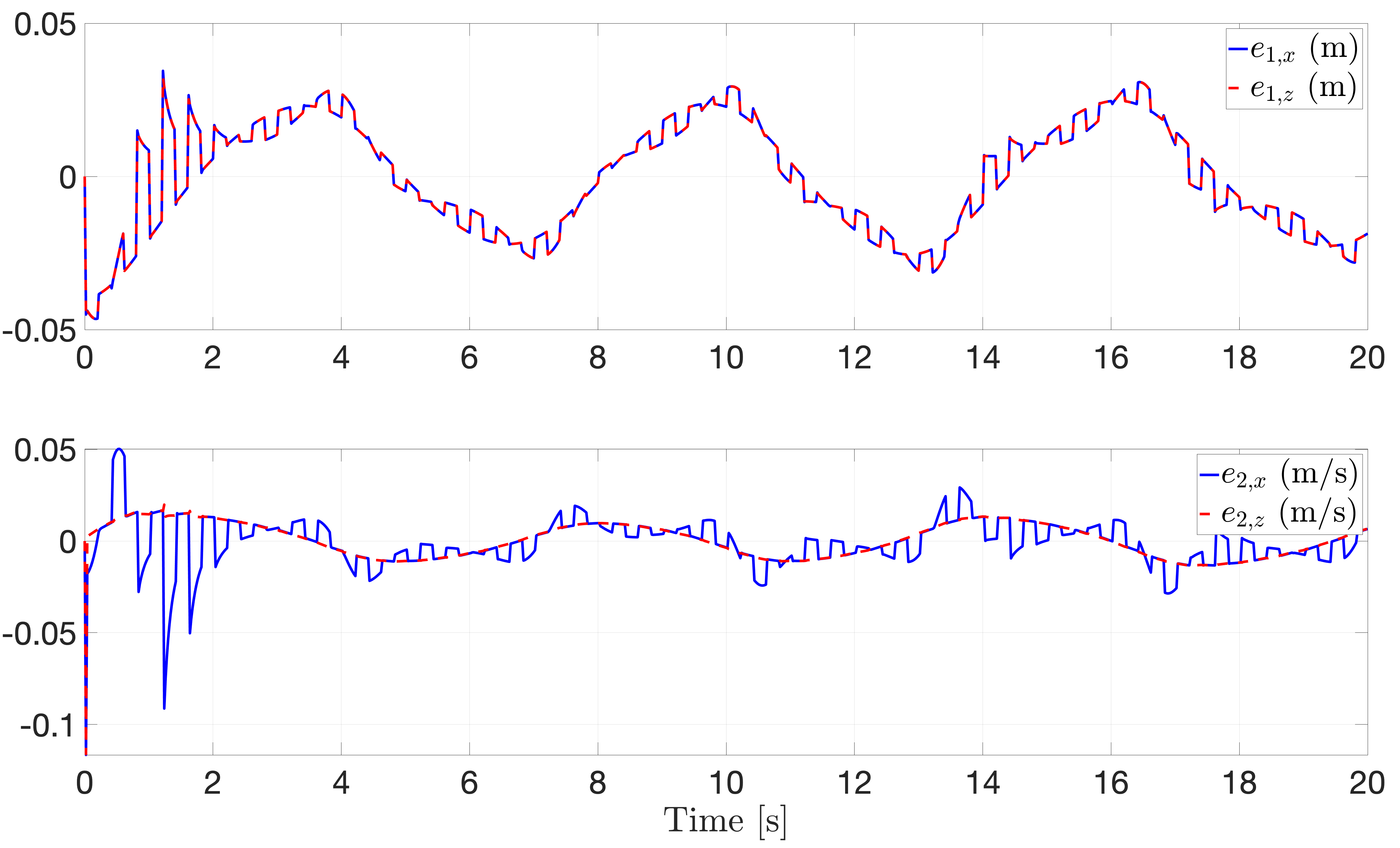}%
\end{center}
\caption{Homogeneous semi-implicit estimation error: ${e}_{1,x}, {e}_{1,z}$ (top) and ${e}_{2,x}, {e}_{2,z}$ (bottom). }
\label{SIHD_error}
\end{figure}

%\vspace{0.5cm}
The system is simulated with the same initial conditions, i.e., $x_1(0) = 0.1$m, $x_2(0) = 2$m/s, and the same time step, i.e., $10^{-5}$s, as those used in the previous section. The homogeneous semi-implicit observer is implemented with the same  time-step of $\delta=0.02$s as previously. The parameters of the observer have been chosen to ensure an adequate convergence of the observation error with respect to 
the systems dynamics. They are set to {$\lambda_1 = 50$, $\lambda_2 = 1000$, and $\alpha = 0.75$}. The initial conditions of the observer states are the same as previously, i.e., $\hat{x}_1(0)=z_1(0) = 0.1$m, $\hat{x}_2(0)=z_2(0) = 0$m/s and the same sine perturbation $0.1 \sin( 0.2 \pi  t)$ is added to the system.
Figure \ref{SIHD_error} illustrates the  estimation errors. Table \eqref{SSE_hom_obs} illustrates the evaluation of the sum of square error with respect to each error of the observer.
Again, similarly to the Luenberger observer, smaller estimation errors are observed for the refined observer $z$, particularly for the second state, highlighting the benefit of the integral-based refinement despite the rough tuning of the homogeneous observer parameters.  This is particularly emphasized in Fig. \ref{SIHD_error}, where the integral part (in red) reduces some residual oscillation (in blue).
Moreover, for both types of observer (Luenberger and homogeneous), in Figs. \ref{Lulu_error} and \ref{SIHD_error}, the low frequency oscillations can be attributed to the terms in $\delta^3$ and higher, which are not exactly compensated.
The homogeneous semi-implicit  observer 
retains the convergence properties, 
thanks to the combination of the homogeneous exponent and the projector \eqref{projectorNi}.  
A direct comparison between the two observer strategies is not meaningful because the parameters have not been tuned to improve properly the dynamics of each estimation.

%
%\begin{figure}[htbp]
%\begin{center}
%\includegraphics[scale=0.11,trim =0 0 0 0,clip=true]{Figures_CDC/SIHD_state.png}%
%\end{center}
%\caption{Homogeneous semi-implicit state estimation: $x_1, \hat{x}_1, \hat{z}_1$ (top) and $x_2, \hat{x}_2, \hat{z}_2$ (bottom).}
%\label{SIHD_state}
%\end{figure}
%
%\begin{table}[!h]
%\begin{center}
%\begin{tabular}{c|c}
%& SSE error \\
%\hline
%estimation error $\hat{x}_1$ & 0.000303  \\
%estimation error $\hat{x}_2$ & 0.000103  \\
%estimation error $\hat{z}_1$ & 0.000303  \\
%estimation error $\hat{z}_2$ & 0.000077 \\
%\end{tabular}
%\caption{SSE error for the homogeneous observer.}
%\label{SSE_hom_obs}
%\end{center}
%\end{table}
\begin{table}[!h]
\begin{center}
\begin{tabular}{c|c|c}
& Luenberger& Homogeneous \\
& observer& observer\\
\hline
estimation error $\hat{x}_1$ & 0.003150 & 0.000303 \\
estimation error $\hat{x}_2$ & 0.012278 & 0.000103\\
estimation error ${z}_1$ & 0.002057 & 0.000303\\
estimation error ${z}_2$ & 0.010887 & 0.000077\\
\end{tabular}
\caption{SSE error for both observers.}
\label{SSE_hom_obs}
\end{center}
\end{table}
%\section{Conclusion} \label{Conclusion}
%This paper proposes a new discretization scheme. It is based on the fact that neither the explicit Euler discretization nor the implicit Euler discretization yields the exact solution. Based on this observation, we proposed an “averaged” Euler-type discretization method. This is also an approximation, but it appears to be more accurate than classical Euler discretizations under certain conditions (i.e., when the sampling period is sufficiently small, that it is a condition for any Euler discretization). Simulation results for a classical observer discretized using the explicit Euler method and the proposed method show that the latter provides greater accuracy. With regard to homogeneous observer discretization—where only the correction terms are discretized using a semi-implicit Euler method, and the nonlinear terms of the system are discretized either using an explicit Euler method or the proposed method—accuracy is again improved with the latter. This work offers numerous avenues for further research, including generalization to other types of nonlinear systems, left inversion under discretization, experimental testing, and application of the method in observer-based control schemes, among others.
%
\section{Conclusion} \label{Conclusion}
This paper addressed the discretization of nonlinear observers,  formulated under the observability output injection form. The proposed methodology relies on a two-step observer structure, where a first prediction of the measured output is used then to evaluate an averaged approximation of the nonlinear output injection over the current sampling interval. This leads to a blended discretization combining a conventional time integration with an output-space averaging.
The proposed framework is independent of the correction mechanism and can therefore be combined with different classes of continuous-time observers. This was illustrated through both a Luenberger observer and a homogeneous semi-implicit observer. 
In the considered numerical example, the proposed discretization generally reduced the estimation errors and the corresponding SSE compared with the conventional implementations. These results illustrate the potential of the proposed integral-based refinement while preserving the underlying observer structure.
The present work constitutes a first step toward a more general discretization framework for nonlinear observers. Future work will focus on establishing stronger theoretical guarantees, including consistency analysis and convergence properties, extending the approach to broader classes of nonlinear systems and validating it experimentally through practical applications.
\section*{Acknowledgments}
This work is supported by the ANR project SlimDisc ANR-24-CE48-2771. 

\bibliographystyle{plain}

\bibliography{Blended_ref.bib}

\end{document}